# Recoil Reshapes Coherent Free-Electron–Light Interactions

Nahid Talebi

*Institute of Experimental and Applied Physics, Kiel University, Kiel, Germany*

*Email: talebi@physik.uni-kiel.de*

**Abstract** – The interaction of free-electron wave packets with light and matter has evolved from a means of probing optical near-field dynamics into a platform for exploring coherent quantum phenomena. Here, we show that classical recoil, through field-induced velocity modulation, renders coherent electron–light interactions sensitive to the spatial structure of both the driving electromagnetic field and the incident electron wave function. Recoil becomes particularly relevant for slow electrons interacting with intense, confined near fields and can accumulate over extended interaction lengths even for faster electrons. By comparing Gaussian and Airy electron wave packets interacting with plasmonic resonances at initial kinetic energies of 1 and 10 keV, we demonstrate that electromagnetic advection reshapes the inelastic energy–momentum distributions and can favor energy gain over loss. Our findings identify classical recoil as a means of controlling coherent free-electron scattering, with implications for recoil-sensitive spectroscopy and electron acceleration.

## Introduction

The interaction of propagating electron wave packets with time-varying electromagnetic fields underpins a broad range of research fields, from laser-driven electron acceleration[1-3] to photon-induced near-field electron microscopy (PINEM)[4-8] and quantum electron optics[9-12]. Several aspects of these interactions can be described within classical electrodynamics, including electron acceleration in laser-driven wakefields[13] and through interactions with gratings or guided electromagnetic waves[14]. In contrast, the coherent diffraction and discrete energy sidebands observed in phenomena such as the Kapitza–Dirac effect[15,16], stimulated Compton scattering[17,18], and PINEM require a quantum-mechanical description of the electron, while the driving electromagnetic fields can often be treated classically. Theoretical descriptions of PINEM and the Kapitza–Dirac effect frequently employ the nonrecoil approximation, in which electrons propagate along prescribed trajectories or are represented by nondispersive wave packets[5,19,20]. Recent extensions have incorporated longitudinal electron dispersion during the interaction[21,22], while retaining a one-dimensional description. Here, we focus instead on the explicit role of field-induced electromagnetic advection.

First-principles numerical approaches have extended the description of coherent electron–light interactions beyond the nonrecoil approximation[23-26], addressing phenomena such as quantum-path interference[27], plasmonic rotors for electron wave packets[28], polarization-dependent interactions[29], and strong-field interaction regimes[30]. Here, we extend the Maxwell–Schrödinger framework to incorporate relativistic corrections and, more importantly, to disentangle the contributions of field-induced recoil and intrinsic quantum dispersion to coherent electron scattering. The classical counterpart of field-induced recoil is the instantaneous velocity modulation and deflection of electrons by electromagnetic fields, including the oscillatory quiver motion well known in electron acceleration physics[31,32].

Starting from a second-order expansion of the relativistic Hamiltonian, we identify the field-dependent recoil contribution as part of an electromagnetic advection operator, closely related to carrier transport in quantum hydrodynamics[33], electromagnetic Madelung formulations[34], and relativistic kinetic theory[35]. We demonstrate that this contribution modifies the strength of coherent electron–light interactions and redistributes scattering probabilities among inelastic energy-gain and energy-loss channels. Remarkably, the sensitivity to recoil is governed not only by the spatial structure of the driving electromagnetic field but also by the amplitude and phase distributions of the incident electron wave function. Unlike intrinsic dispersion, electromagnetic advection depends explicitly on the driving field, providing a route toward controlling coherent electron scattering through the joint engineering of electron wave function and electromagnetic near fields.

Our starting point is the spin-independent relativistic Hamiltonian $\hat{H} = \sqrt{m^2c^4 + \hat{\boldsymbol{\pi}}^2c^2} - e\varphi,$ where $m$ is the electron rest mass, $c$ is the speed of light in vacuum, $\hat{\boldsymbol{\pi}} = \hat{\mathbf{p}} + e\vec{A}$ is the kinetic momentum operator, which includes the canonical momentum operator $\hat{\mathbf{p}} = -i\hbar\vec{\nabla}$ and the vector potential $\vec{A}$, $e$ is the elementary charge, and $\varphi$ is the scalar potential. We consider an electron initially propagating along the z-axis with kinetic momentum $p_0 = \hbar k_z$. For interaction regimes in which the initial electron momentum is sufficiently large, i.e., $\hbar k_z \gg eA$ throughout the interaction, and the momentum spread and transferred momentum remain small relative to the initial momentum, the kinetic momentum operator can be written as $\hat{\boldsymbol{\pi}} = p_0\hat{z} + \delta\hat{\boldsymbol{\pi}}$ with $\delta\hat{\boldsymbol{\pi}} = e\vec{A} + \delta\hat{\vec{p}}$, where $\delta\hat{\vec{p}}$ denotes the deviation of the canonical momentum. Expanding the relativistic Hamiltonian in a Taylor series and retaining terms of orders $O\left(\delta\hat{\boldsymbol{\pi}}\right)$ and $O\left(\delta\hat{\boldsymbol{\pi}}^2\right)$, we obtain the following envelope equation (see Supplementary Note 1 for the full derivation):

$$i\hbar\left(\partial_t + \vec{v}^{\text{adv}} \cdot \vec{\nabla} + \frac{1}{2}\vec{\nabla} \cdot \vec{v}^{\text{adv}}\right)\psi_0 = \left(\hat{H}_{\text{nr}} + \hat{H}_{\text{dis}}\right)\psi_0 \tag{1}$$

Here, $\vec{v}^{\text{adv}} = \left(v_0 + em^{-1}\gamma^{-3}A_z\right)\hat{z} + em^{-1}\gamma^{-1}\vec{A}_{\perp}$ is the advection velocity,

$$\hat{H}_{\text{dis}} = -\frac{\hbar^2}{2m\gamma}\left(\nabla_{\perp}^2 + \frac{1}{\gamma^2}\partial_z^2\right), \tag{2}$$

denotes the dispersive recoil Hamiltonian, and

$$\hat{H}_{\text{nr}} = \frac{e^2}{2m\gamma}\left(A_{\perp}^2 + \frac{1}{\gamma^2}A_z^2\right) + \left(ev_0A_z - e\varphi\right), \tag{3}$$

is the nonrecoil interaction Hamiltonian. Here, $\gamma = \left(1 - v_0^2/c^2\right)^{-1/2}$ is the Lorentz factor. The nonrecoil Hamiltonian comprises the linear coupling underlying PINEM and the quadratic ponderomotive interaction, both contributing to a Volkov-type phase modulation of the electron wave function[36,37]. $\hat{H}_{\text{dis}}$ governs intrinsic dispersion, independently of the applied light field. For extended interaction geometries, however, dispersive evolution during the interaction can modify the population of the gain and loss channels. In the nonrelativistic limit, an initially Gaussian wave packet broadens during free propagation according to $\sigma_e = \sigma_z\sqrt{\left(1 + \left(\hbar t/2m\sigma_z^2\right)^2\right)}$, where $\sigma_z$ is the initial longitudinal Gaussian width[38].

Here, we primarily investigate the influence of electromagnetic advection on coherent electron–light interactions. The advection velocity varies in both space and time, reflecting the field-dependent contribution to electron transport in the Coulomb gauge. Together with the intrinsic dispersive dynamics, electromagnetic advection can induce both a displacement of the wave-packet centroid and a redistribution of its spatial probability density. For a locally sinusoidal field dominated by the vector-potential contribution, when $E_z \approx 0.1 m\gamma^3 v_0 \omega_{\mathrm{ph}}/e$, where $E_z$ is the peak longitudinal electric-field amplitude, the estimated quiver-velocity amplitude reaches 10% of the initial electron velocity. For electrons with an initial kinetic energy of 1 keV and light at 800 nm, this corresponds to approximately 25 V $nm^{-1}$, comparable to local field amplitudes estimated for ultrashort laser excitation of plasmonic nanoantennas[39] and sharp tips[40].

Beyond the peak electric-field amplitude, the influence of electromagnetic advection on coherent electron–light interactions is strongly governed by the initial spatial structure of the electron wave function. In particular, when steep wave-function gradients overlap spatiotemporally with large vector-potential components along these gradients, the field-dependent advection term can become substantial, leading to pronounced momentum redistribution and wave-packet deformation, even for electrons with initial kinetic energies as high as 10 keV.

To demonstrate this, we first perform first-principles simulations of a 10-keV electron interacting with laser-induced plasmonic resonances of four gold nanoparticles forming a gap resonator[30]. For simplicity, we consider a two-dimensional configuration. Each nanoparticle has a radius of 20 nm, and the center-to-center distances along $z$ and $x$ are 50 nm and 80 nm, respectively.

We compare two initial electron wave packets: a Gaussian[38] and an Airy wave packet. Both have a longitudinal width of 118 nm. Airy electron beams have been experimentally demonstrated[41] and provide a particularly interesting case for study. They belong to the class of self-accelerating waves exhibiting a parabolic trajectory of the main probability lobe[42]. Ideal Airy wave packets can preserve their profiles even in spatially homogeneous, time-varying potentials. Although ideal Airy functions are infinitely extended and nonnormalizable, their finite counterparts exhibit approximate propagation invariance, self-healing, and a curved main-lobe trajectory over finite propagation distances[41,43,44]. As we show below, inelastic scattering from localized, time-dependent plasmonic fields can markedly distort an Airy wave packet, through the interplay of electromagnetic advection and coherent phase modulation.

The envelope of the initial Airy wave packet is given by

$$\psi_0(x,z) = N \cdot \mathrm{Ai}\left(\frac{x-x_0}{x_A}\right) \mathrm{Ai}\left(\frac{z-z_0}{z_A}\right) \exp\left(\alpha_x \frac{x-x_0}{x_A}\right) \exp\left(\alpha_z \frac{z-z_0}{z_A}\right), \tag{4}$$

where $x_A = z_A = 10\,\mathrm{nm}$, $\alpha_x = 0.4$, and $\alpha_z = 0.1$. The intrinsic acceleration of the main lobe of the ideal Airy wave packet along the propagation direction is estimated as $a_z = \hbar^2/2m^2\gamma^6 z_A^3 \approx 5.97 \cdot 10^{-9}\,\mu\mathrm{m\,fs}^2$, which is negligible over the interaction distances considered here compared with the field-induced acceleration. The exponential factors truncate the oscillatory tails of the Airy function and yield a finitely extended, normalizable matter wave[45].

The gap resonator is excited by a coherent $z$-polarized light pulse with a temporal width of 50 fs (FWHM), a peak incident field amplitude of 1 V $nm^{-1}$, a central wavelength of 800 nm, and a beam waist of 1.2 μm (Figs. 1a and 1d). The field is enhanced within the gaps, producing a localized scalar potential with a peak value of 20 V and a spatial extent of about 50 nm in each dipolar lobe (Fig. 1d). The x-component of the electric field is also strongly localized (Fig. 1a). The z-component of the vector potential is more spatially extended, whereas its x-component is small compared with $A_z$ near the structure (Supplementary Fig. S1), favoring longitudinal over transverse field-induced velocity modulation. The wave packets undergo only minor real-space deformation during the short interaction (about 7 fs; Supplementary Fig. S2), yet exhibit pronounced broadening in momentum space. While the longitudinal momentum distribution remains relatively symmetric for the Gaussian wave packet, the Airy wave packet exhibits strongly asymmetric broadening toward positive momentum transfer (Figs. 1b and 1e). The interplay between electromagnetic advection and coherent phase modulation produces prominent interference fringes along both longitudinal and transverse directions. We calculate the PINEM spectrum as $\Sigma(E) = \int dk_x \left|\tilde{\psi}(k_x, k_z)\right|^2 \hbar^2 k^2 / 2m_0$, with $k^2 = k_x^2 + k_z^2$.[30]

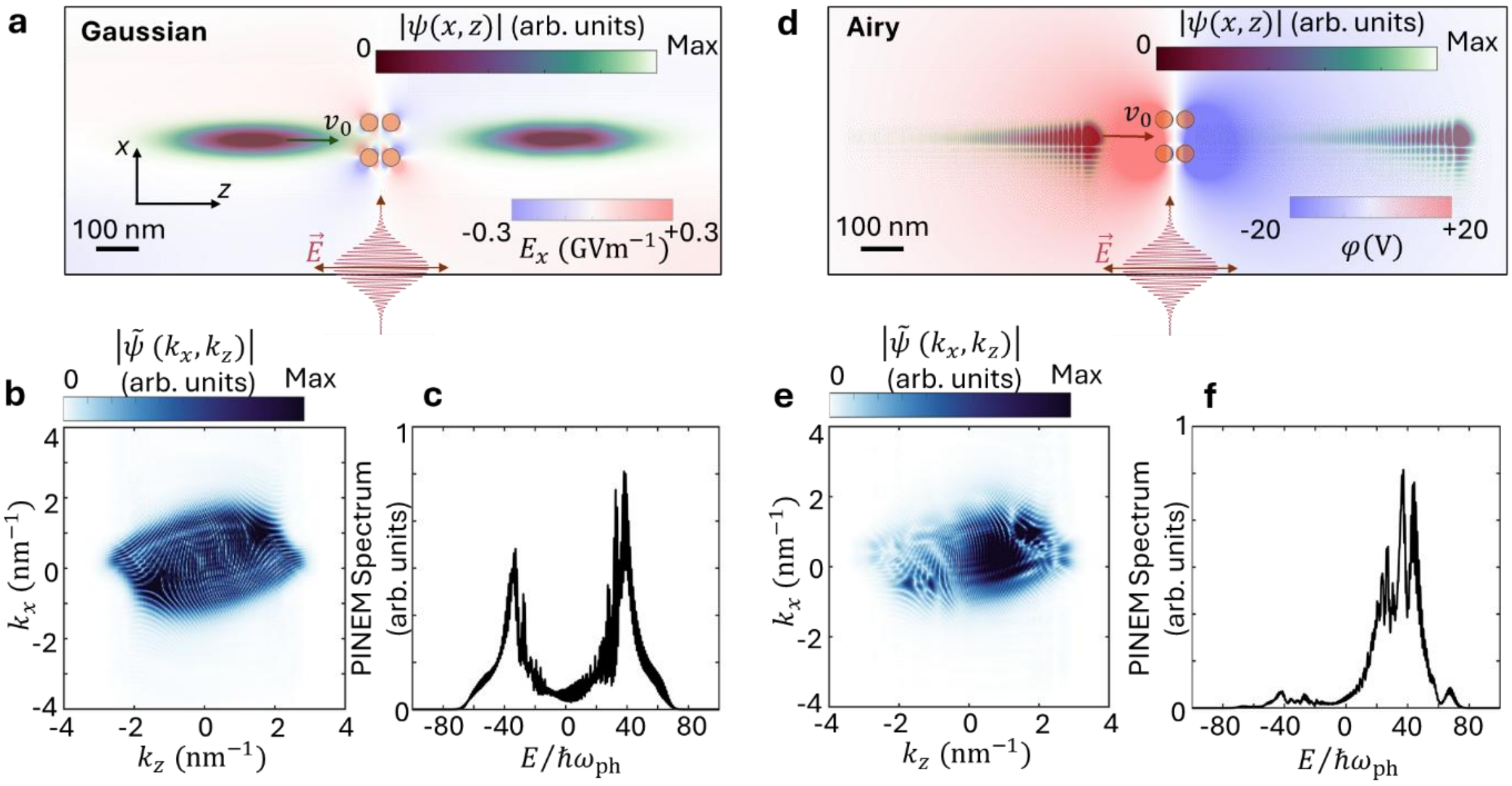

**FIG. 1.** Asymmetric energy-loss and energy-gain channels. An initially Gaussian (a–c) or Airy (d–f) electron wave packet interacting with laser-induced localized plasmonic excitations of four Au nanoparticles. Snapshots of the spatial distributions of (a) the x-component of the electric field and (d) the scalar potential are overlaid on the real-space wave-function amplitudes. (b, e) Momentum-space wave-function amplitudes and (c, f) PINEM spectra after the interaction. Both incident wave packets have a longitudinal width of 118 nm and an initial kinetic energy of 10 keV.

For the Airy wave packet, the energy-gain channels extend up to $73\hbar\omega_{\mathrm{ph}}$, whereas the imbalance between gain and loss is less pronounced for the Gaussian wave packet (Figs. 1c and 1f). The estimated peak field-induced longitudinal velocity modulation for an incident field amplitude of 1 V $nm^{-1}$ is $v_z^{\mathrm{adv}} = 0.0012\,v_0$, whereas the largest positive longitudinal momentum shifts exceed the corresponding instantaneous quiver-momentum scale. This suggests that the initial asymmetry of the wave function and the evolution over successive field oscillations can favor energy gain in coherent scattering beyond the instantaneous quiver-velocity scale.

Next, we consider an Airy electron wave packet interacting with a double-gap split-ring resonator (SRR) excited by a coherent z-polarized laser pulse with a peak incident field amplitude of 0.5 V $nm^{-1}$ and a duration of 50 fs. The width and height of each U-shaped arm are 320 nm and 150 nm, respectively, the metal trace width is 30 nm, and the gaps between the arms are 20 nm.

The electron has an initial kinetic energy of 1 keV and an Airy wave-packet envelope given by Eq. (4), with $x_A = z_A = 10\,\mathrm{nm}$, $\alpha_x = 0.4$, and $\alpha_z = 0.1$. The 20-nm gaps lead to strong field confinement, as evidenced by the scalar potential (Supplementary Fig. S3). In contrast to the nanoparticle arrangement, the resonant SRR near field, with its pronounced magnetic response and spatial retardation, gives rise to comparable magnitudes of $A_x$ and $A_z$.

The longer interaction leads to more pronounced wave-packet deformation, already visible immediately after the interaction (Fig. 2a and Supplementary Fig. S4). Subsequent dispersive free-space propagation further modifies the Airy profile (Fig. 2b). After a propagation time of 1.25 ps, the real-space distribution resembles the momentum-space distribution after appropriate spatial rescaling, analogous to the far-field regime in Fourier optics.

As in the nanoparticle geometry, electromagnetic advection leads to an asymmetric redistribution of the energy-gain and loss channels (Figs. 2c and 3). Comparing Gaussian and Airy wave packets interacting with the same SRR, with and without field-dependent advection, reveals the dependence of the inelastic scattering probabilities on the incident wave-packet shape (Fig. 3 and Supplementary Fig. S4). In both cases considered here, including electromagnetic advection preferentially enhances the energy-gain channels.

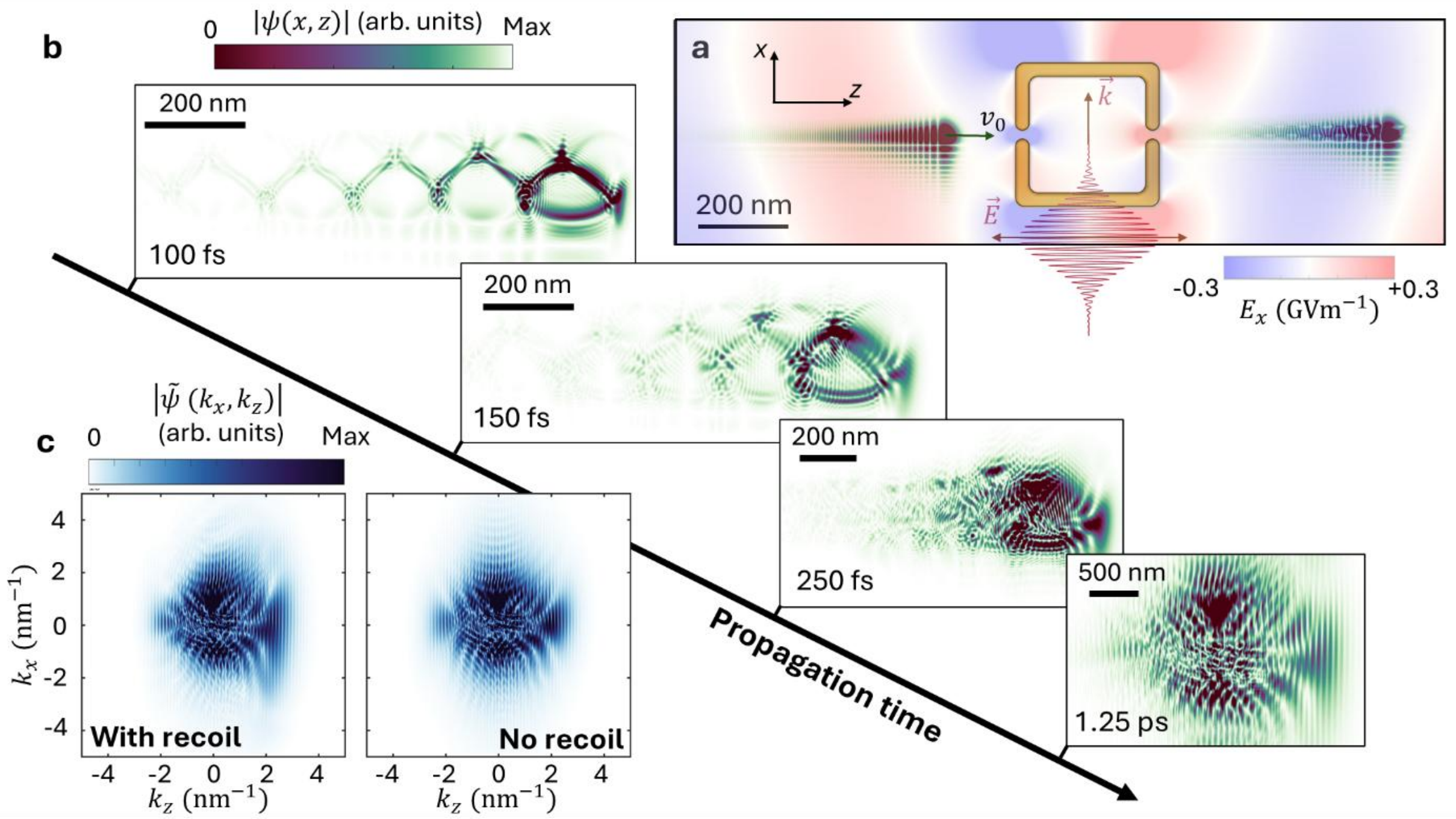

**FIG. 2.** Inelastic scattering of an Airy electron wave packet by the plasmonic near field of a double-gap SRR. (a) Real-space wave-function amplitudes before and after the interaction, overlaid on a snapshot of the x-component of the electric field. The initial kinetic energy and longitudinal width of the electron wave packet are 1 keV and 100 nm, respectively. (b) Dispersive free-space evolution of the modulated Airy wave packet at the indicated times. (c) Momentum-space wave-function amplitudes after interaction, calculated with the full Hamiltonian (left) and with the field-dependent advection contribution omitted (right).

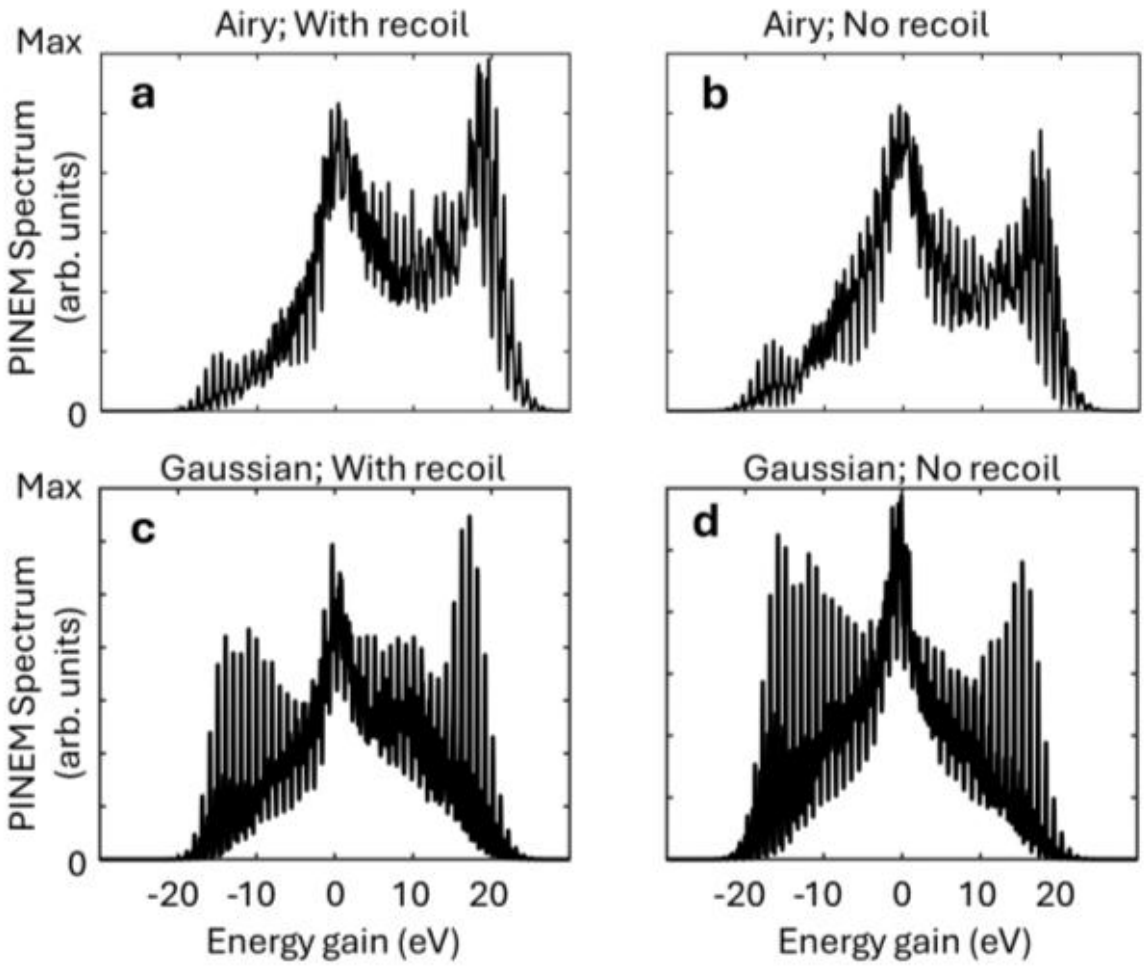

**FIG. 3.** PINEM spectra for Airy (a, b) and Gaussian (c, d) electron wave packets interacting with the SRR shown in Fig. 2, with (a, c) and without (b, d) the field-dependent advection contribution.

Our results demonstrate that, alongside phase matching[46-49], electromagnetic advection can favor strong coherent electron–light interactions and enhance the population of energy-gain channels. Electromagnetic advection establishes a coupling between the spatial structure of the driving electromagnetic field and the gradients of the electron wave function, providing a mechanism for controlling coherent inelastic scattering beyond the conventional nonrecoil approximation.Plasmonic near fields with enhanced field amplitudes and suitably engineered interaction lengths could thus provide a means of enhancing electron acceleration. Importantly, the initial shape of the electron wave packet governs its response to electromagnetic advection and can contribute to breaking the symmetry between energy-gain and energy-loss channels. These results open a pathway toward jointly engineering electromagnetic near fields and electron wave packets for recoil-sensitive electron spectroscopy, microscopy, and acceleration.

## Acknowledgements

This project received funding from the Volkswagen Foundation (Momentum Grant), European Research Council (ERC Consolidator Grant UltraSpecT with no. 101170341; ERC Proof-of-Concept Grant UltraCoherentCL with no. 101157312) and from Deutsche Forschungsgemeinschaft (Grant no. 554905035 and 447330010).

Supplementary Information

# Recoil Reshapes Coherent Free-Electron–Light Interactions

Nahid Talebi

*Institute of Experimental and Applied Physics, Kiel University, Kiel, Germany*

## Supplementary Note 1.

The spin-independent relativistic Hamiltonian for the interaction of an electron with an electromagnetic field is given by

$$\hat{H} = \sqrt{m^2 c^4 + \hat{\boldsymbol{\pi}}^2 c^2} - e\varphi, \tag{1}$$

with the kinetic momentum operator given by

$$\hat{\boldsymbol{\pi}} = e\vec{A} + \hat{\vec{p}}, \tag{2}$$

where $\hat{\vec{p}}$ is the canonical momentum operator, $\vec{A}$ is the vector potential, and $\varphi$ is the scalar potential. We assume an electron initially propagating with momentum $\vec{p} = p_0 \hat{z}$, sufficiently large that the momentum deviation remains small relative to the initial momentum. The total kinetic momentum can then be written as

$$\hat{\boldsymbol{\pi}} = p_0 \hat{z} + \delta\hat{\boldsymbol{\pi}} = p_0 \hat{z} + e\vec{A} + \delta\hat{\vec{p}}. \tag{3}$$

We expand the kinetic part of the Hamiltonian in a Taylor series:

$$\begin{aligned}
\hat{H} &= \sqrt{m^2 c^4 + c^2 \left( p_0 \hat{z} + \delta\hat{\boldsymbol{\pi}} \right)^2} = \sqrt{\underbrace{m^2 c^4 + p_0^2 c^2}_{E_0^2} + \underbrace{c^2 \left( \left( \delta\hat{\boldsymbol{\pi}} \right) \cdot \left( \delta\hat{\boldsymbol{\pi}} \right) + 2 p_0 \delta\hat{\boldsymbol{\pi}}_z \right)}_{\delta p'^2}} \\
&= E_0 \sqrt{1 + \frac{\delta p'^2}{E_0^2}} = E_0 + \frac{1}{2} \frac{\delta p'^2}{E_0} - \frac{1}{8} \frac{\delta p'^4}{E_0^3} \\
&= E_0 + \frac{1}{2} \frac{c^2 \left( \left( \delta\hat{\boldsymbol{\pi}} \right) \cdot \left( \delta\hat{\boldsymbol{\pi}} \right) + 2 p_0 \delta\hat{\boldsymbol{\pi}}_z \right)}{E_0} - \frac{1}{8} \frac{c^4 \left( \left( \delta\hat{\boldsymbol{\pi}} \right) \cdot \left( \delta\hat{\boldsymbol{\pi}} \right) + 2 p_0 \delta\hat{\boldsymbol{\pi}}_z \right)^2}{E_0^3}.
\end{aligned} \tag{4}$$

Here, $E_0 = \gamma m c^2$, and the group velocity is $v_0 = \left. \dfrac{\partial E}{\partial p_z} \right|_{p_0} = \dfrac{c^2 p_0}{E_0} = \dfrac{p_0}{m \gamma_0}$.

We first collect the terms linear in $\delta\hat{\boldsymbol{\pi}}$:

$$\hat{H}_{O\left(\delta\hat{\boldsymbol{\pi}}\right)} = \frac{1}{2} \frac{c^2 2 p_0 \delta\hat{\boldsymbol{\pi}}_z}{E_0} = \frac{c^2 p_0 \delta\hat{\boldsymbol{\pi}}_z}{E_0} = v_0 \delta\hat{\boldsymbol{\pi}}_z = v_0 \left( -i\hbar \frac{\partial}{\partial z} + e A_z \right) \tag{5}$$

The terms of order $O\left(\delta\hat{\boldsymbol{\pi}}^2\right)$ are given by

$$\hat{H}_{O\left(\delta\hat{\boldsymbol{\pi}}^2\right)} = \frac{1}{2}\frac{c^2\left(\left(\delta\hat{\boldsymbol{\pi}}\right)\cdot\left(\delta\hat{\boldsymbol{\pi}}\right)\right)}{E_0} - \frac{1}{8}\frac{c^4\left(2p_0\delta\hat{\boldsymbol{\pi}}_z\right)^2}{E_0^3} = \frac{c^2}{2E_0}\left(\delta\hat{\boldsymbol{\pi}}_\perp^2 + \delta\hat{\boldsymbol{\pi}}_z^2 - \frac{c^2p_0^2}{E_0^2}\delta\hat{\boldsymbol{\pi}}_z^2\right)$$

$$= \frac{1}{2m\gamma}\delta\hat{\boldsymbol{\pi}}_\perp^2 + \frac{1}{2m\gamma}\delta\hat{\boldsymbol{\pi}}_z^2\left(1 - \underset{v_0^2/c^2}{\frac{c^2p_0^2}{E_0^2}}\right) = \frac{1}{2m\gamma}\delta\hat{\boldsymbol{\pi}}_\perp^2 + \frac{1}{2m\gamma^3}\delta\hat{\boldsymbol{\pi}}_z^2. \tag{6}$$

Retaining the first- and second-order contributions and restoring the scalar potential, we obtain the effective Hamiltonian (up to the constant reference energy):

$$\hat{H} = v_0\left(-i\hbar\frac{\partial}{\partial z} + eA_z\right) + \frac{1}{2m\gamma}\left(-i\hbar\vec{\nabla}_\perp + e\vec{A}_\perp\right)^2 + \frac{1}{2m\gamma^3}\left(-i\hbar\frac{\partial}{\partial z} + eA_z\right)^2 - e\varphi, \tag{7}$$

which can be explicitly expanded as

$$\hat{H} = v_0\left(-i\hbar\frac{\partial}{\partial z} + eA_z\right) + \frac{1}{2m\gamma}\left(-\hbar^2\nabla_\perp^2 + e^2\vec{A}_\perp^2 - i\hbar e\left(\vec{\nabla}_\perp\cdot\vec{A}_\perp\right) - 2i\hbar e\vec{A}_\perp\cdot\vec{\nabla}_\perp\right)$$

$$+ \frac{1}{2m\gamma^3}\left(-\hbar^2\frac{\partial^2}{\partial z^2} + e^2A_z^2 - i\hbar e\frac{\partial}{\partial z}\left(A_z\right) - 2i\hbar eA_z\frac{\partial}{\partial z}\right) - e\varphi. \tag{8}$$

Restoring the constant reference energy, the time-dependent equation of motion is given by

$$i\hbar\left(\frac{\partial}{\partial t} + v_0\frac{\partial}{\partial z}\right)\psi = E_0\psi + \frac{-\hbar^2}{2m\gamma}\left(\nabla_\perp^2 + \frac{1}{\gamma^2}\frac{\partial^2}{\partial z^2}\right)\psi + \frac{-i\hbar e}{m\gamma}\left(\vec{A}_\perp\cdot\vec{\nabla}_\perp + \frac{1}{\gamma^2}A_z\frac{\partial}{\partial z}\right)$$

$$+ \frac{-i\hbar e}{2m\gamma}\left(\vec{\nabla}_\perp\cdot\vec{A}_\perp + \frac{1}{\gamma^2}\frac{\partial A_z}{\partial z}\right)\psi + \frac{e^2}{2m\gamma}\left(\vec{A}_\perp^2 + \frac{1}{\gamma^2}A_z^2\right)\psi + \left(ev_0A_z - e\varphi\right)\psi. \tag{9}$$

In contrast to the isotropic nonrelativistic Schrödinger equation, the Coulomb gauge does not eliminate the four$^{th}$ term on the right-hand side because of the different longitudinal and transverse relativistic weights[36]. This term simplifies to

$$\frac{-i\hbar e}{2m\gamma}\left(-1 + \frac{1}{\gamma^2}\right)\psi\frac{\partial A_z}{\partial z} = \frac{i\hbar e\beta^2}{2m\gamma}\psi\frac{\partial A_z}{\partial z}. \tag{10}$$

We now introduce the envelope ansatz

$$\psi\left(\vec{r},t\right) = \psi_0\left(\vec{r},t\right)e^{-\frac{i}{\hbar}\left(E_0t - p_0z\right)}, \tag{11}$$

Substituting the ansatz of Eq. (11) into Eq. (9) and using Eq. (10) yields

$$i\hbar\left(\partial_t + v_0\partial z\right)\psi_0 = -\frac{\hbar^2}{2m\gamma}\left(\nabla_\perp^2 + \frac{1}{\gamma^2}\partial_z^2\right)\psi_0 - \frac{ie\hbar}{m\gamma}\left(\vec{A}_\perp\cdot\vec{\nabla}_\perp + \frac{A_z}{\gamma^2}\partial_z\right)\psi_0$$

$$+\frac{ie\hbar\beta_0^2}{2m\gamma}\left(\partial_z A_z\right)\psi_0 + \frac{e^2}{2m\gamma}\left(\vec{A}_\perp^2 + \frac{1}{\gamma^2}A_z^2\right)\psi_0 + \left(ev_0A_z - e\varphi\right)\psi_0. \tag{12}$$

Equation (12) can be separated into contributions that describe distinct physical mechanisms. We write it as

$$i\hbar\left(\partial_t\psi_0 + v_0\partial_z\psi_0\right) = \hat{H}_{\text{nr}}\psi_0 + \hat{H}_{\text{dis}}\psi_0 + \hat{H}_{\text{r}}\psi_0 + \hat{H}_{\text{G}}\psi_0, \tag{13}$$

Here, $\hat{H}_{\text{dis}} = -\frac{\hbar^2}{2m\gamma}\left(\nabla_\perp^2 + \frac{1}{\gamma^2}\partial_z^2\right)$ governs the intrinsic dispersive evolution of the wave packet, $\hat{H}_{\text{r}} = -\frac{ie\hbar}{m\gamma}\left(\vec{A}_\perp\cdot\vec{\nabla} + \frac{1}{\gamma^2}A_z\partial_z\right)$ is the field-dependent first-order differential operator describing electromagnetic advection, and $\hat{H}_{\text{G}} = +\frac{ie\hbar\beta_0^2}{2m\gamma}\left(\partial_z A_z\right)$ is its associated divergence correction, expressed here in the Coulomb gauge. The last term, $\hat{H}_{\text{nr}} = \frac{e^2}{2m\gamma}\left(A_\perp^2 + \frac{1}{\gamma^2}A_z^2\right) + \left(ev_0A_z - e\varphi\right)$, is the nonrecoil interaction Hamiltonian.

Moving the field-dependent first-order derivatives to the left-hand side, we recast Eq. (13) as

$$i\hbar\left(\partial_t + \left(v_0 + \frac{e}{m\gamma^3}A_z\right)\partial_z + \frac{e}{m\gamma}\vec{A}_\perp\cdot\vec{\nabla}_\perp\right)\psi_0 = \left(\hat{H}_{\text{nr}} + \hat{H}_{\text{dis}} + \hat{H}_{\text{G}}\right)\psi_0, \tag{14}$$

where the advection velocity is defined as

$$\vec{v}^{\,\text{adv}} = \left(v_0 + \frac{e}{m\gamma^3}A_z\right)\hat{z} + \left(\frac{e}{m\gamma}\vec{A}_\perp\right). \tag{15}$$

The divergence of the advection velocity is given by $\vec{\nabla}\cdot\vec{v}^{\,\text{adv}} = \frac{e}{m\gamma^3}\partial_z A_z + \frac{e}{m\gamma}\vec{\nabla}\cdot\vec{A}_\perp$. In the Coulomb gauge ($\vec{\nabla}\cdot\vec{A} = 0 \Rightarrow \vec{\nabla}\cdot\vec{A}_\perp = -\partial_z A_z$), this reduces to $\vec{\nabla}\cdot\vec{v}^{\,\text{adv}} = \frac{e}{m\gamma}\left(\frac{1}{\gamma^2} - 1\right)\partial_z A_z = -\frac{e\beta^2}{m\gamma}\partial_z A_z$. Consequently, $\hat{H}_{\text{G}} = +\frac{ie\hbar\beta_0^2}{2m\gamma}\left(\partial_z A_z\right) = -\frac{i\hbar}{2}\vec{\nabla}\cdot\vec{v}^{\,\text{adv}}$, which accounts for the divergence correction required for Hermitian transport. The envelope equation can therefore be written in the compact form

$$i\hbar\left(\partial_t + \vec{v}^{\,\text{adv}}\cdot\vec{\nabla} + \frac{1}{2}\vec{\nabla}\cdot\vec{v}^{\,\text{adv}}\right)\psi_0 = \left(\hat{H}_{\text{nr}} + \hat{H}_{\text{dis}}\right)\psi_0. \tag{16}$$

Interestingly, although the Dirac Hamiltonian is linear in the electromagnetic vector potential, the quadratic ponderomotive interaction emerges naturally upon perturbative elimination of the negative-energy components of the Dirac spinor[50]. Our spin-independent expansion of the relativistic energy also indicates that higher-order momentum terms, beyond those retained here, can generate additional vector-potential-dependent interactions ( $\hat{H}_{O\left(\delta\hat{\boldsymbol{\pi}}^{3}\right)}$, $\hat{H}_{O\left(\delta\hat{\boldsymbol{\pi}}^{4}\right)}$, ...).

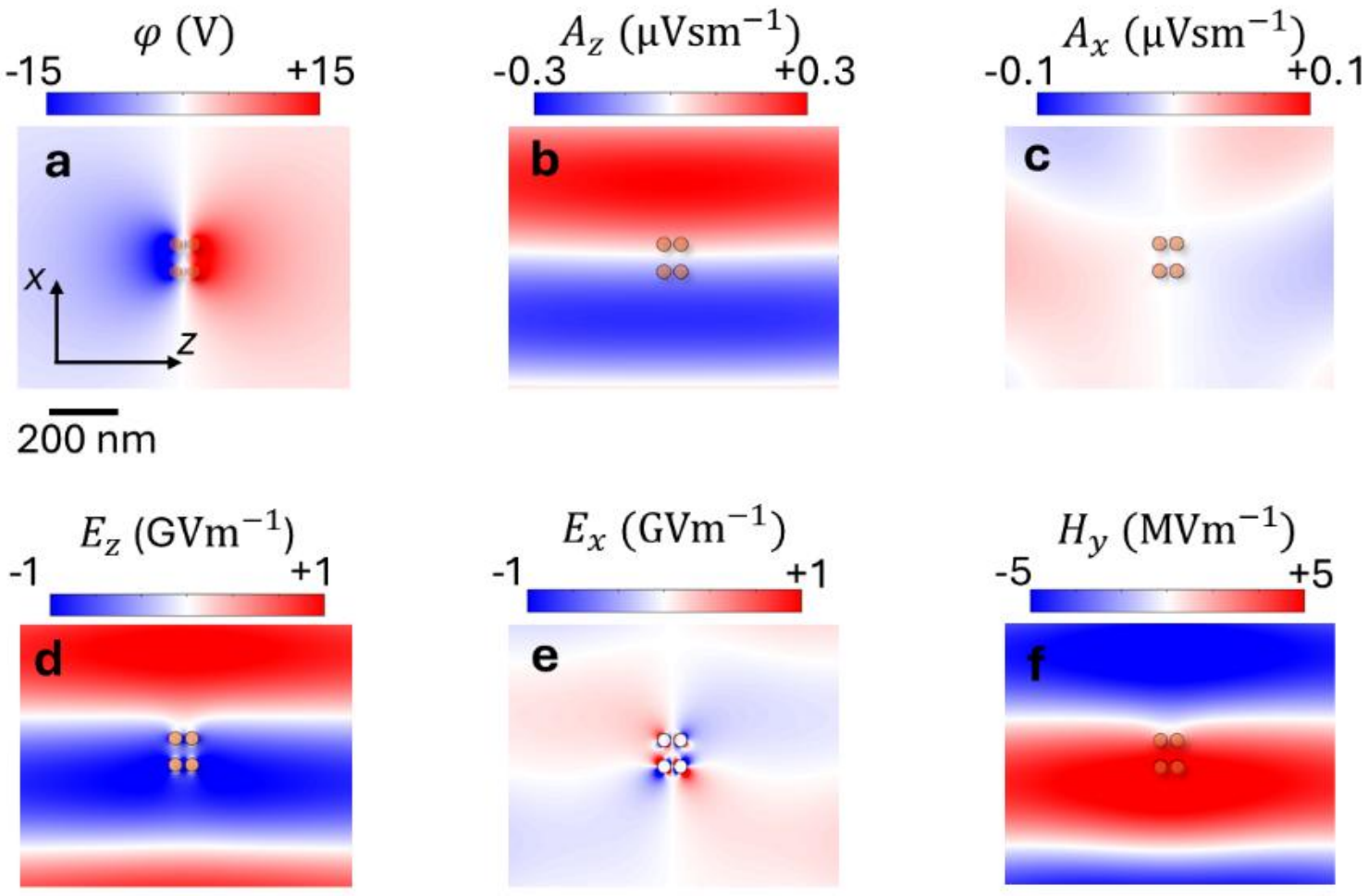

**Supplementary Fig. S1**. Spatial distributions of the electromagnetic fields and potentials for four gold nanoparticles arranged as shown. The central wavelength of the z-polarized laser excitation is 800 nm. Each nanoparticle has a radius of 20 nm, and the center-to-center distances along z and x are 50 nm and 80 nm, respectively.

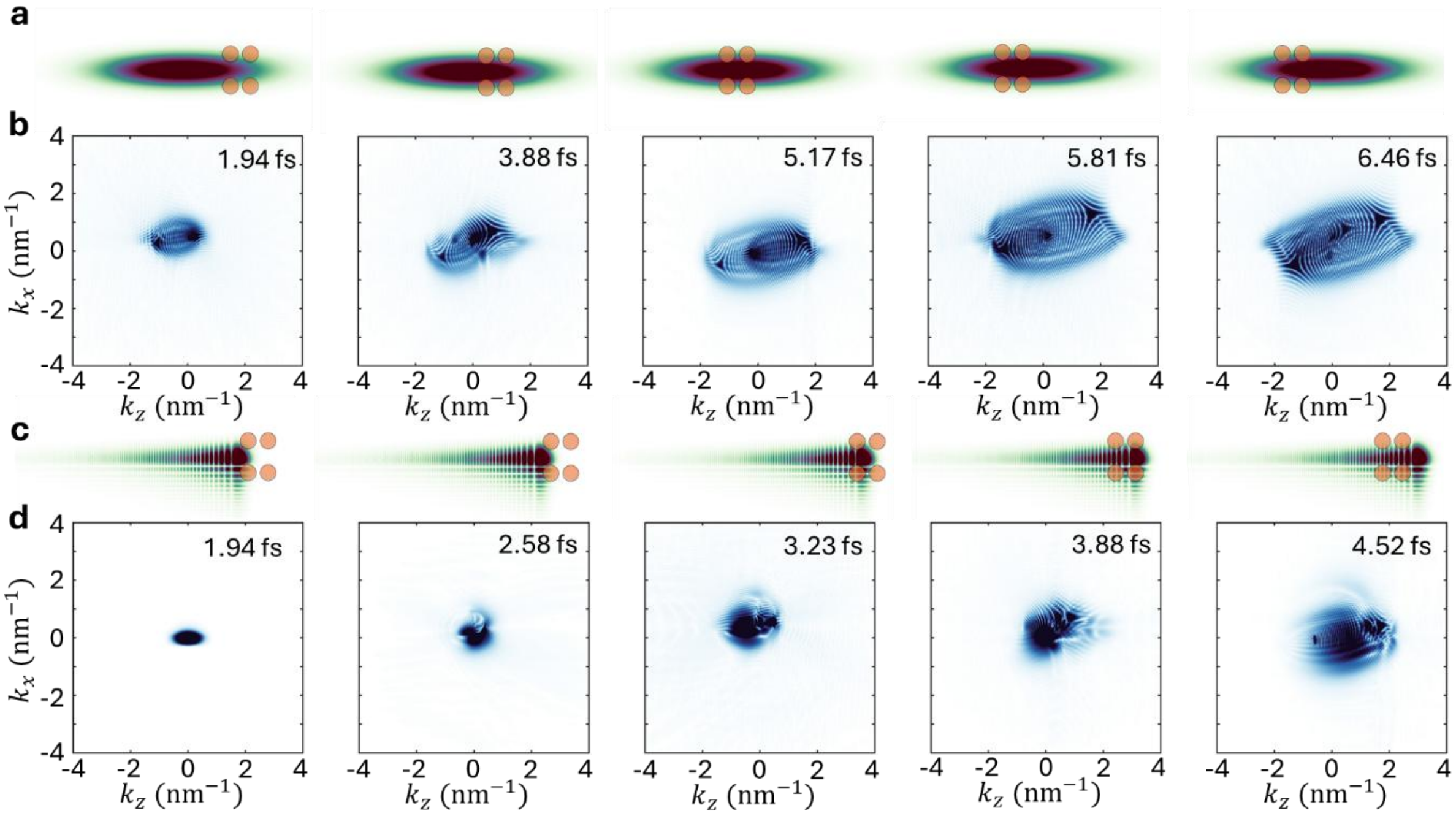

**Supplementary Fig. S2.** Real-space and momentum-space wave-function amplitudes at the indicated interaction times for a Gaussian (a, b) and an Airy (c, d) electron wave packet interacting with the laser-induced near fields of four gold nanoparticles. The interaction and structural parameters are given in the main text (Fig. 1).

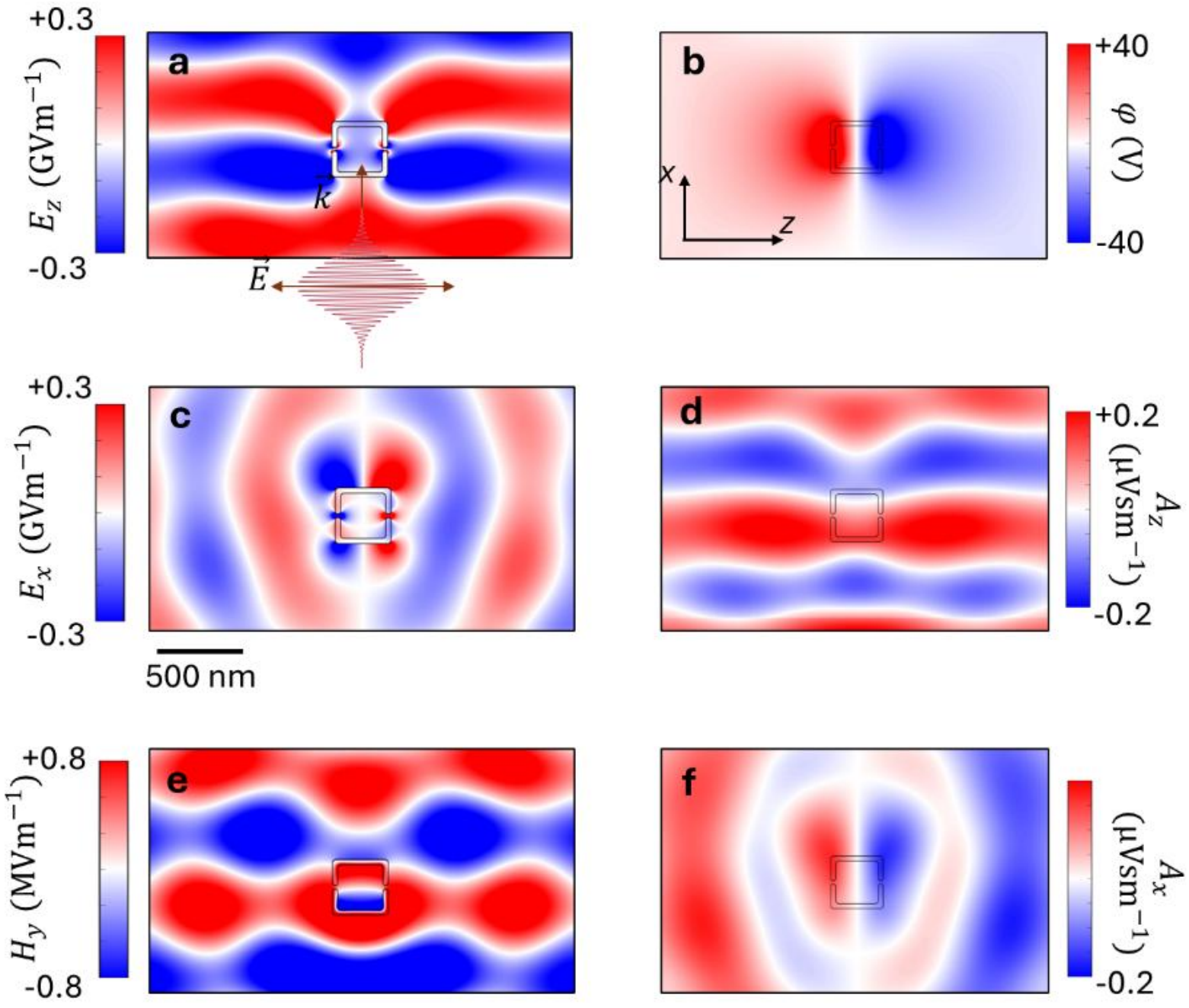

**Supplementary Fig. S3.** Spatial distributions of the electromagnetic fields and potentials for the double-gap split-ring resonator. The central wavelength of the z-polarized laser excitation is 800 nm. Each U-shaped arm has a width of 320 nm and a height of 150 nm, the metal trace width is 30 nm, and the gaps between the arms are 20 nm.

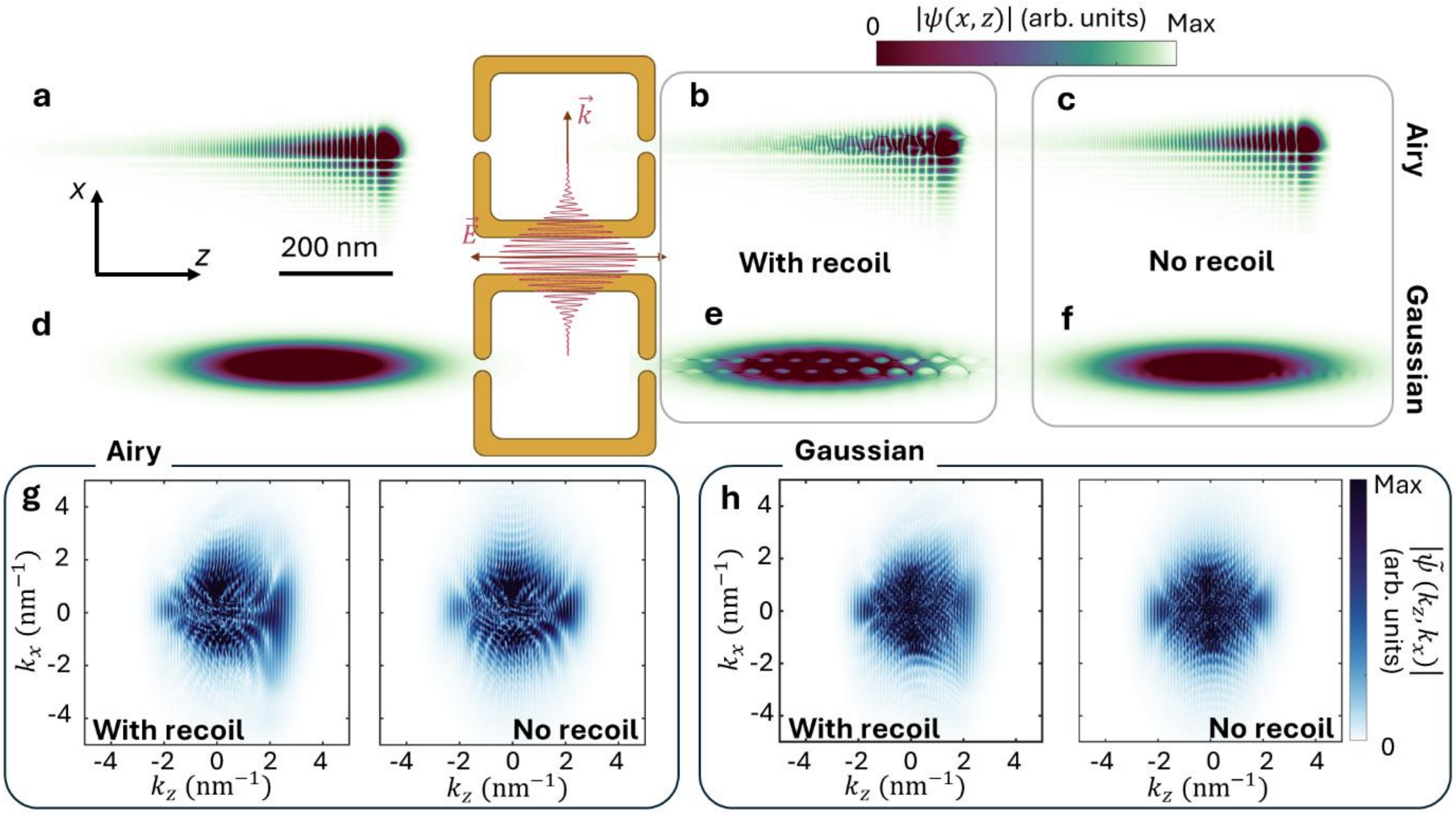

**Supplementary Fig. S4.** Comparison of Airy (a–c) and Gaussian (d–f) electron wave packets interacting with the split-ring resonator, with the field distributions shown in Supplementary Fig. S3. Real-space wave-function amplitudes before the interaction (a, d) and after the interaction, with (b, e) and without (c, f) field-dependent advection. Momentum-space wave-function amplitudes for (g) Airy and (h) Gaussian wave packets, with (left) and without (right) advection.